\documentclass[letterpaper]{article}  
\usepackage{aaai2027}   
\usepackage[hyphens]{url}   
\usepackage{graphicx}  
\usepackage{natbib}   
\usepackage{caption}  
\usepackage{algorithm}
\usepackage{algorithmic}

\usepackage{enumitem}
\usepackage{xcolor}
\usepackage{xspace}
\usepackage{url}
\usepackage{amsmath,amssymb}
\usepackage{microtype}
\usepackage{multirow}
\usepackage{pifont}
\usepackage{tabularx} 
\usepackage{array}
\newcommand{\cmark}{\ding{51}}
\newcommand{\xmark}{\ding{55}}

\usepackage{newfloat}
\usepackage{listings}
\DeclareCaptionStyle{ruled}{labelfont=normalfont,labelsep=colon,strut=off}  
\floatstyle{ruled}
\newfloat{listing}{tb}{lst}{}
\floatname{listing}{Listing}

\usepackage{booktabs}

\nocopyright

\title{SpaceSlot: Source-Aware Perception and Language Reasoning for Dynamic Binaural Scenes}
\author{
    Xiang Lin\textsuperscript{\rm 1}, Chong Feng\textsuperscript{\rm 1,2}\corresponding, Jiu Sha\textsuperscript{\rm 1}, Ge Shi\textsuperscript{\rm 1},\\ Hang Lin\textsuperscript{\rm 3}, Chunji Lv\textsuperscript{\rm 1}, Jiawei Chen\textsuperscript{\rm 1}, Shuanghong Huang\textsuperscript{\rm 1}, Yanghao Zhou\textsuperscript{\rm 1}
}
\affiliations{
    \textsuperscript{\rm 1}School of Computer Science and Technology, Beijing Institute of Technology, Beijing, China\\
    \textsuperscript{\rm 2}Southeast Academy of Information Technology, Beijing Institute of Technology, Putian, China\\
    \textsuperscript{\rm 3}School of Mechanical Engineering and Automation, Fuzhou University, Fuzhou, China\\
    rexarlin56@gmail.com
}

\begin{document}

\maketitle

\begin{abstract}

Recent spatial audio-language models have begun to address dynamic scenes, yet grounding language in source-level spatial structure remains difficult when multiple sources move and overlap over time. Existing datasets provide limited support for reasoning over binaural scenes with source-level trajectories over azimuth, elevation, and distance, together with concurrently moving sources. Moreover, latent scene features leave source correspondence implicit, whereas relying only on explicit predictions can discard complementary acoustic evidence. To address these limitations, we introduce \textbf{BinaSpace}, a rendered dataset of 333K binaural clips with source-level annotations across ten motion patterns and 610K question-answer pairs spanning single- and two-source scenes. We further propose \textbf{SpaceSlot}, which establishes source correspondence through competitive temporal slots and provides the language model with aligned latent evidence and explicit source predictions. SpaceSlot achieves DoA errors of $9.88^\circ$ and $28.55^\circ$ in single- and two-source settings, respectively, and reaches 82.25\% accuracy on BinaSpace-QA, while showing competitive transfer on STAR-Bench and improved performance on small real-recording probes after lightweight calibration.

\end{abstract}

\begin{table*}[t!]
\centering
\small 
\renewcommand{\arraystretch}{1.15}
\begin{tabularx}{\textwidth}{l *{4}{c} X *{2}{c}}
\toprule
\textbf{Dataset}
  & \textbf{Format}
  & \textbf{Az.}
  & \textbf{El.}
  & \textbf{Dist.}
  & \textbf{Motion Annotation}
  & \textbf{Multi-src}
  & \textbf{QA} \\
\midrule
SpatialSoundQA~\cite{zheng2024bat}
  & Bin. & $360^\circ$ & \cmark & \cmark & \cmark & \cmark & \cmark \\
Hear You Are~\cite{ryu2026hear}
  & Bin. & $360^\circ$ & \cmark & \cmark & \cmark & \cmark & \cmark \\
\midrule
STARSS23~\cite{shimada2023starss23}
  & FOA/MIC & $360^\circ$ & \cmark & \xmark & unstructured & \cmark & \xmark \\
MRSAudio~\cite{guo2026mrsaudio}
  & Bin./FOA & $360^\circ$ & \cmark & \xmark & unstructured & \cmark & \xmark \\
SO-QA~\cite{zhu2026spatial}
  & FOA & $360^\circ$ & \cmark & \cmark & unstructured & \cmark & \cmark \\
STAR-Bench$^\dagger$~\cite{liu2025star}
  & Bin. & $360^\circ$ & \cmark & \cmark & unstructured & \cmark & \cmark \\
\midrule
SAMUR Benchmark$^\dagger$~\cite{sridhar2025spatial}
  & Stereo & $180^\circ$ & \xmark & \cmark & unstructured & \cmark & \cmark \\
ST-AudioQA~\cite{hyun2026spatio}
  & FOA & $360^\circ$ & \cmark & \cmark & unstructured & \cmark & \cmark \\
AudioMotionBench$^\dagger$~\cite{sun2026audiomotionbenchevaluatingauditorymotion}
  & Bin. & $360^\circ$ & \xmark & \xmark & structured (8 types) & \xmark & \cmark \\
SpatialAQA~\cite{krishna2026spatial}
  & Stereo & $180^\circ$ & \xmark & \cmark & structured (4 types) & \cmark & \cmark \\
\midrule
BinaSpace (Ours)
  & Bin. & $360^\circ$ & \cmark & \cmark & structured (10 types) & \cmark & \cmark \\
\bottomrule
\end{tabularx}
\caption{Comparison with representative spatial audio datasets and benchmarks.
Format: Bin.\ = binaural two-channel; FOA = first-order ambisonics; MIC = microphone array.
Az. / El. / Dist.: azimuth / elevation / distance annotations.
Motion Annotation: unstructured = moving sources with unspecified or unknown motion patterns;
structured ($n$ types) = $n$ systematically designed motion patterns with per-clip type labels.
$^\dagger$Evaluation-only benchmark (no training split).}
\label{tab:dataset_comparison}
\end{table*}

\section{Introduction}

Recent audio-language models have enabled open-ended question answering about complex acoustic scenes~\cite{gong2024listen,tang2024salmonn}. However, most existing efforts primarily focus on recognizing acoustic events and semantic content, while providing limited source-level spatial grounding~\cite{chu2024qwen2,ghosh2026audio}. Spatial reasoning requires models to determine not only which sound sources are present, but also where they are located, how they move, and how they relate to one another~\cite{luo2026sail,liu2025star}. This capability is valuable for embodied agents and AR/VR systems, where spatial audio provides cues about off-screen or occluded sources~\cite{voigt2024impact}. We therefore investigate dynamic binaural spatial audio understanding across static and moving scenes with up to two active sources, employing captions for alignment and evaluating primarily via spatial question answering.

Bridging binaural perception and language reasoning in this setting remains challenging. On the data side, existing benchmarks provide limited joint coverage of fine-grained motion, multi-source interactions, and language supervision. Static spatial QA datasets do not capture temporal source trajectories~\cite{zheng2024bat}, while motion-oriented benchmarks may restrict movement to simplified planar settings or provide evaluation data without corresponding training splits~\cite{sridhar2025spatial,sun2026audiomotionbenchevaluatingauditorymotion,krishna2026spatial}. As summarized in Table~\ref{tab:dataset_comparison}, few existing resources jointly provide source-level 3D trajectories, motion annotations, multi-source scenes, and paired language supervision in a binaural setting. 

On the modeling side, prior work supports spatial QA and structured spatial representations~\cite{zheng2024bat, hu2025salmspatialaudiolanguage,krishna2026spatial}, while concurrent work introduces time-ordered trajectory features for dynamic-source reasoning~\cite{hyun2026spatio}. We instead focus on organizing concurrently active sources from a compact binaural mixture before language generation. Temporal latent features retain rich evidence but leave source correspondence implicit, whereas explicit predictions provide accessible structure but may omit residual evidence and inherit perception errors. This motivates a source-structured interface combining aligned latent features and explicit predictions.

To address these limitations, we introduce \textbf{BinaSpace}, a rendered binaural dataset comprising 333K acoustic scenes and approximately 610K question-answering annotations. BinaSpace provides source-level trajectories with full azimuth and a controlled elevation range, and systematically covers ten motion patterns in controlled single- and two-source scenes. By organizing the data around source trajectories and scene composition, it supports controlled evaluation of dynamic spatial perception, source-wise scene understanding, and language reasoning. Built on BinaSpace, \textbf{SpaceSlot} implements this source-structured perception-to-reasoning design. Drawing on track-wise assignment in multi-source localization~\cite{cao2021improved,shimada2022multi}, competitive temporal slots establish source correspondence while jointly modeling source multiplicity and motion. A Q-Former~\cite{li2023blip} then exposes both slot-wise latent evidence and aligned explicit source predictions to the language model. SpaceSlot achieves DoA errors of $9.88^\circ$ and $28.55^\circ$ in single- and two-source settings, respectively, and 82.25\% accuracy on BinaSpace-QA; controlled ablations verify the roles of source organization and complementary evidence.

\begin{figure*}[t]
\centering
\IfFileExists{fig/spatial-dataset2.pdf}{%
    \includegraphics[width=\textwidth]{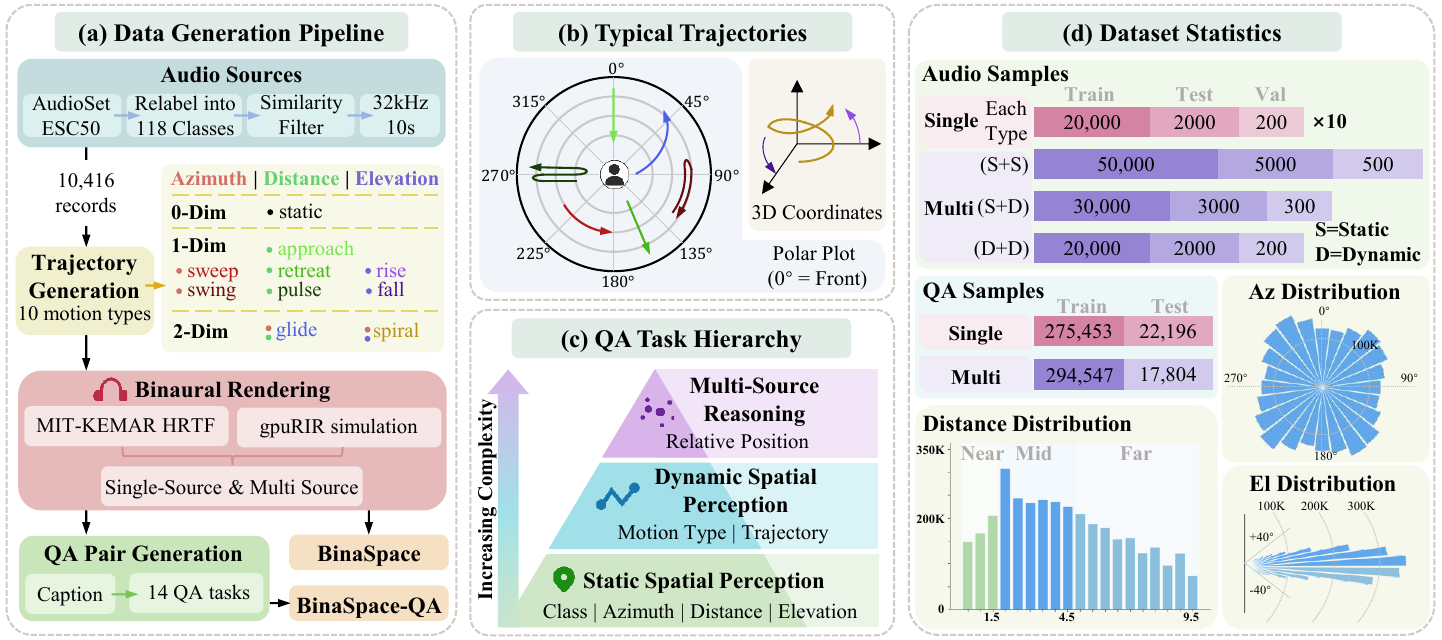}%
}{%
    \fbox{\parbox[c][2.15in][c]{0.96\textwidth}{\centering
    Placeholder for the four-panel BinaSpace overview figure\\[0.4em]
    (a) generation pipeline \quad (b) representative trajectories \quad
    (c) QA hierarchy \quad (d) dataset statistics}}
}
\caption{Overview of BinaSpace. (a) Isolated sound events are assigned controlled spatial trajectories and rendered as single-source or multi-source binaural scenes with room acoustics. (b) Representative trajectories illustrate the dynamic motion patterns defined in three-dimensional space. (c) Language supervision spans static perception, dynamic perception, and multi-source spatial reasoning. (d) Corpus statistics summarize the audio splits, scene compositions, and spatial-attribute distributions.}
\label{fig:binaspace_overview}
\end{figure*}

Our contributions are:

\begin{itemize}
    \item We construct \textbf{BinaSpace}, a rendered binaural dataset comprising 333K clips and 610K QA pairs, with source-level 3D trajectories, ten controlled motion patterns, and language supervision across single- and two-source scenes.

    \item We introduce \textbf{SpaceSlot}, a source-structured perception-to-reasoning framework that organizes mixed binaural evidence into competitive temporal slots before prediction and couples each slot's latent features with aligned explicit predictions of geometry, motion, existence, and semantics.

    \item Controlled encoder and interface comparisons isolate the benefits of slot competition, staged source-slot training, and complementary latent and structured evidence, while cross-benchmark evaluation and limited-scale real-recording probes assess transfer beyond BinaSpace.
\end{itemize}

\section{Related Work}

\subsection{Spatial Localization and Source Tracking}

Sound event localization and detection (SELD) jointly estimates event activity, class, and direction, and has been extensively studied in the DCASE series~\cite{adavanne2018sound,politis2022starss22datasetspatialrecordings}. A central issue is how to represent multiple active sources. ACCDOA couples activity and direction in a Cartesian vector, Multi-ACCDOA extends this representation to overlapping same-class events, and event-independent networks use track-wise outputs with permutation-invariant training~\cite{shimada2021accdoa, shimada2022multi,cao2021improved}. These works provide the localization foundation for source-slot modeling, but generally stop at detection-localization metrics rather than language-conditioned spatial reasoning.

\subsection{Spatial Audio-Language Benchmarks}

Spatial audio-language benchmarks extend localization labels into complex natural-language questions about source category, position, motion, and spatial relations. Existing resources include real spatial recordings and multi-task spatial annotations~\cite {shimada2023starss23,guo2026mrsaudio}, as well as audio-visual spatial queries with both sound and visual context~\cite {chen2026savvy}. Other benchmarks focus on dynamic movement questions or evaluation-only spatial reasoning tasks~\cite {liu2025star,sun2026audiomotionbenchevaluatingauditorymotion}. These benchmarks cover important pieces of the problem, but only partially align dynamic binaural trajectories, source-level annotations, and language supervision.

\subsection{Spatial Audio LLMs}

Recent spatial audio LLMs vary in recording format and interface. Two-channel systems support spatial QA, geometry-aware reasoning, and moving-source understanding~\cite{zheng2024bat,biswas2025owl,krishna2026spatial}. FOA-based approaches learn spatial representations for reasoning and extend to dynamic acoustic scenes~\cite{devnani2024learning,sakshi2025spurplugandplayframeworkintegrating}. PhaseCoder derives geometry-agnostic spatial tokens from multichannel audio and microphone coordinates~\cite{dementyev2026phasecoder}. However, preserving source correspondence while combining latent evidence with explicit source states remains underexplored in overlapping dynamic scenes.

\section{BinaSpace Dataset}

BinaSpace connects source-level spatial perception with language reasoning over the same acoustic scenes. 
It is built from isolated source recordings, controlled trajectories, rendered single- and two-source binaural scenes, and paired caption-QA supervision. Figure~\ref{fig:binaspace_overview} presents the overall pipeline, representative trajectories, task hierarchy, and corpus statistics. 

\subsection{Dataset Construction}

As shown in Figure~\ref{fig:binaspace_overview}(a), we collect isolated sound events from AudioSet~\cite{gemmeke2017audio} and ESC-50~\cite{piczak2015esc}. Because source labels are used for both acoustic supervision and language generation, we map the original labels to a unified vocabulary and remove categories that are semantically ambiguous or difficult to distinguish reliably. All recordings are preprocessed with uniform sampling rate and fixed duration. We split the source recordings before spatial rendering to prevent the same underlying event from appearing across the training, validation, and test sets.

Each example contains a 10-second binaural waveform $\mathbf{x}\in\mathbb{R}^{2\times T}$ with one or two active sources. For each source $s$ and temporal index $n\in{\{1,\ldots,10\}}$, BinaSpace provides azimuth, elevation, and distance, together with motion type and sound-event class. Azimuth spans the full horizontal plane, with $0^{\circ}$ denoting the frontal direction; elevation ranges from $-40^{\circ}$ to $40^{\circ}$, and distance ranges from 0.5 to 10~m.

The trajectory taxonomy includes one static condition and nine dynamic patterns covering horizontal, vertical, periodic, and compound motion. Representative examples are shown in Figure~\ref{fig:binaspace_overview}(b). Minimum-displacement constraints ensure dynamic categories correspond to observable spatial changes, while distance-stratified sampling improves near-far region coverage. Given a source recording and its trajectory, we render binaural audio using the MIT KEMAR HRTF dataset~\cite{gardner1994hrtf} and simulate indoor reverberation with gpuRIR~\cite{diaz2021gpurir}. In multi-source scenes, sources are rendered independently under identical room settings then merged into one binaural waveform for uniform cross-source room acoustics.

\begin{figure*}[t!]
\centering
\IfFileExists{fig/spatial-method.pdf}{%
    \includegraphics[width=\textwidth]{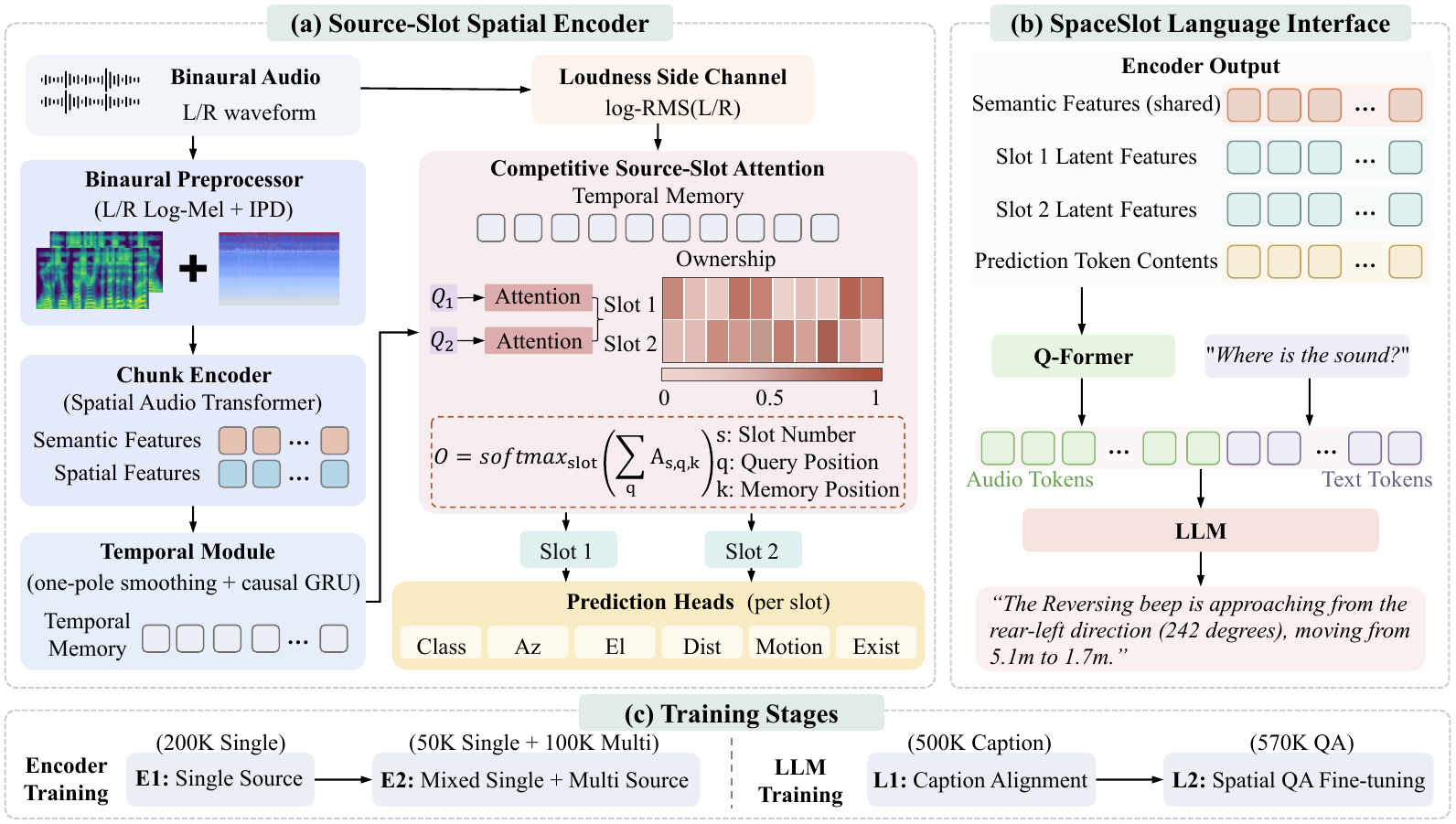}%
}{%
    \fbox{\parbox[c][2.15in][c]{0.96\textwidth}{\centering
    Placeholder for the three-panel model pipeline figure\\[0.4em]
    (a) Source-Slot Spatial Encoder \quad (b) SpaceSlot Language Interface \quad
    (c) Training stages}}
}
\caption{Overview of SpaceSlot. (a) The source-slot spatial encoder predicts source-level geometry, motion, and semantics from binaural audio. (b) The SpaceSlot language interface exposes both latent slot features and explicit prediction tokens to the LLM. (c) Training proceeds through encoder pretraining on single-source scenes (E1), mixed-source encoder training (E2), caption alignment (L1), and QA adaptation (L2).}
\label{fig:spatial_method_overview}
\end{figure*}

\subsection{Language Supervision and Quality Control}
We generate language supervision directly from the structured acoustic scene annotations. Caption templates describe each simulated scene at complementary levels, including global summaries, source-specific motion, and fine-grained spatial attributes. We use GLM-5~\cite {zeng2026glm} to diversify their surface forms while preserving the annotated content. This process yields a pool of 1.9M captions, from which we sample a balanced set of 500K examples for training.

BinaSpace-QA uses task-specific templates with controlled GLM-5 rewriting. As shown in Figure~\ref{fig:binaspace_overview}(c), its 14 question types form a three-level hierarchy of increasing spatial complexity. Static spatial perception covers source semantics and instantaneous attributes such as source azimuth, elevation, and distance. Dynamic spatial perception evaluates motion states, trajectory patterns, and temporal changes in source position. Multi-source reasoning further requires comparing source locations and motion states and reasoning about their spatial relationships. Answers and options are deterministically derived from scene annotations, with GLM-5 restricted to answer-preserving question rewriting. Training uses both open-answer and multiple-choice formats, while evaluation uses multiple choice for reliable automatic scoring.

The final corpus holds 333K binaural clips. BinaSpace-QA contains 570K training and 40K evaluation pairs, partitioned by scene so that all questions derived from one scene remain in the same split. Audio splits, scene compositions, question types, and spatial distributions are summarized in Figure~\ref{fig:binaspace_overview}(d). Multi-source scenes are grouped by whether neither, one, or both sources move, enabling evaluation under distinct motion compositions. Evaluation questions are sampled to provide coverage across all task categories. We run annotation-based consistency checks and manually inspect sampled captions and QA pairs for alignment with underlying spatial attributes.

\section{SpaceSlot}

\subsection{Architecture and Formulation}

Figure~\ref{fig:spatial_method_overview} illustrates the overall architecture of SpaceSlot, which connects source-aware binaural perception with spatial language reasoning. Given a binaural waveform $\mathbf{x}\in\mathbb{R}^{2\times T}$ and a textual question $\mathbf q$, the spatial encoder produces shared semantic features, source-specific latent representations, and structured source predictions:
\begin{equation}
\mathbf h^{\mathrm{sem}},\;
\left\{ \mathbf H_s,\hat{\mathcal Y}_s \right\}_{s=1}^{S}
= f_{\mathrm{enc}}(\mathbf x).
\end{equation}
Here, $\mathbf h^{\mathrm{sem}}$ denotes a shared semantic feature, $\mathbf H_s$ is the temporal latent feature sequence of source slot $s$, and $\hat{\mathcal Y}_s$ contains predicted source attributes, including existence, spatial trajectory, motion category, and sound-event class. We set $S=2$ for scenes with up to two active sources. In single-source scenes, one slot is matched to the active source and the other is supervised as inactive.

The language interface combines shared semantic features, source-specific latent features, and prediction features encoding explicit spatial and semantic attributes. While the prediction features expose structured source states, $\mathbf H_s$ preserves complementary acoustic and temporal evidence. A Q-Former integrates these inputs into audio tokens aligned with the LLM embedding space:

\begin{equation}
\mathbf Z^{\mathrm{aud}}
= f_{\mathrm{QF}}\left(
\mathbf h^{\mathrm{sem}},
\left\{\mathbf H_s,\hat{\mathcal Y}_s\right\}_{s=1}^{S}
\right),
\end{equation}
where $\mathbf Z^{\mathrm{aud}}$ denotes the resulting source-aware audio tokens aligned with the LLM embedding space. The textual question is embedded by the LLM tokenizer and embedding layer as $\mathbf Z^{\mathrm{txt}}=E_{\mathrm{LLM}}(\mathbf q)$. The audio tokens are prepended to these text tokens, and the language model autoregressively generates the answer:
\begin{equation}
p(\mathbf y\mid\mathbf x,\mathbf q)=
\prod_{\ell=1}^{L}
p(y_{\ell}\mid y_{<\ell},[\mathbf Z^{\mathrm{aud}};\mathbf Z^{\mathrm{txt}}]).
\end{equation}
This formulation binds latent features and explicit source states under a shared slot index before language generation while retaining residual acoustic evidence.

\subsection{Source-Slot Spatial Encoder}

\begin{table*}[t!]
\centering
\small 
\renewcommand{\arraystretch}{1.1}
\begin{tabularx}{\textwidth}{l *{10}{>{\centering\arraybackslash}X}}
\toprule
& \multicolumn{5}{c}{\textbf{Single-source}} & \multicolumn{5}{c}{\textbf{Multi-source}} \\
\cmidrule(lr){2-6} \cmidrule(lr){7-11}
\textbf{Variant}
& DoA$\downarrow$ & Dist$\downarrow$ & Dist@0.5$\uparrow$ & Motion$\uparrow$ & Class$\uparrow$
& DoA$\downarrow$ & Dist$\downarrow$ & Dist@0.5$\uparrow$ & Motion$\uparrow$ & Class$\uparrow$ \\
\midrule
\multicolumn{11}{l}{\textit{Stage~E1}} \\
\quad Full model               & \textbf{5.91} & \textbf{0.54} & \textbf{60.80} & \textbf{94.64} & \textbf{74.18} & — & — & — & — & — \\
\quad w/o loudness pathway     & 8.28 & 0.95 &  43.41 &  87.10 &  71.24 & — & — & — & — & — \\
\midrule
\multicolumn{11}{l}{\textit{Stage~E2}} \\
\quad Full model               & \textbf{9.88} & \textbf{0.67} & \textbf{52.57} & \textbf{91.77} & \textbf{72.90} & \textbf{28.55} & \textbf{1.36} & \textbf{28.45} & \textbf{76.43} & \textbf{42.75} \\
\quad w/o slot competition     & 10.91 & 0.70 & 50.27 & 89.85 & 69.30 & 33.10 & 1.64 & 21.11 & 71.47 & 36.14 \\
\quad w/o loudness pathway     & 10.65 & 0.75 & 47.68 & 90.16 &  71.14 & 30.47 & 1.48 & 25.83 &  72.45 & 38.95 \\
\quad w/o single-source replay  & 37.82 & 1.09 & 29.73 & 58.91 & 21.14 & 35.96 & 1.72 & 20.76 & 68.08 & 33.40 \\
\quad w/o E1 initialization         & 34.23 & 1.07 & 36.05 & 37.11 & 54.06 & 45.27 & 1.80 & 18.83 & 65.26 & 24.39 \\
\bottomrule
\end{tabularx}
\caption{Encoder ablations on BinaSpace.
E1 trains a single-slot model on single-source scenes, while the full E2 model initializes from E1 and trains a two-slot encoder on mixed single- and multi-source data.
DoA and Dist are mean absolute errors; Dist@0.5 is accuracy within 0.5\,m; Motion and Class are accuracies (\%).
Best results within each stage are shown in bold.}
\label{tab:encoder_ablation}
\end{table*}

\paragraph{Binaural and temporal representation.}
The waveform is divided into $N=10$ non-overlapping one-second chunks. Each chunk is represented by concatenated left/right log-mel spectrograms and sine--cosine interaural phase difference features, which are processed by a pretrained Spatial Audio Transformer. Learnable frequency aggregation produces a compact temporal sequence, augmented with logarithmic RMS energy from both channels. Causal smoothing and a unidirectional GRU yield the temporal memory $\mathbf M=(\mathbf M_1,\ldots,\mathbf M_N)$, while the mean encoder feature provides the shared semantic representation $\mathbf h^{\mathrm{sem}}$.

An RMS context module and a lightweight loudness GRU capture absolute and temporally varying energy cues. These features are fused with the slot representations as complementary evidence for distance estimation.

\begin{table*}[t!]
\centering
\small 
\setlength{\tabcolsep}{3.5pt}
\renewcommand{\arraystretch}{1.08}
\begin{tabularx}{\textwidth}{l *{8}{>{\centering\arraybackslash}X}}
\toprule
\textbf{Model} & \textbf{Sem.} & \textbf{Sta-Az} & \textbf{Sta-El} & \textbf{Sta-Dist} & \textbf{Dyn-Traj} & \textbf{Dyn-Attr} & \textbf{Relation} & \textbf{Overall} \\
\midrule
\multicolumn{9}{l}{\textit{Off-the-shelf models without BinaSpace training}} \\
BAT~\cite{zheng2024bat} & 4.95 & 12.07 & 1.44 & 6.67 & 7.24 & 1.60 & 6.76 & 6.79 \\

Qwen2.5-Omni~\cite{xu2025qwen25omnitechnicalreport} & 58.58 & 36.15 & 29.79 & 27.52 & 31.95 & 38.20 & 56.48 & 37.66 \\
Kimi-Audio~\cite{ding2025kimi} & 64.09 & 26.71 & 28.62 & \textbf{33.24} & 30.67 & 38.80 & 54.57 & 35.40 \\
MiDashengLM~\cite{dinkel2025midashenglm} & 58.24 & 34.50 & \underline{31.64} & \underline{30.62} & \underline{46.29} & 41.60 & 57.52 & 39.44 \\
Qwen3-Omni~\cite{xu2025qwen3} & \underline{65.63} & \underline{36.15} & \textbf{33.50} & 20.95 & \textbf{48.86} & \textbf{47.00} & \textbf{59.91} & \underline{40.36} \\
Gemini-3.1-Pro~\cite{google2026gemini31pro} & \textbf{68.51} & \textbf{44.29} & 18.21 & 27.86 & 39.24 & \underline{44.80} & \underline{58.67} & \textbf{40.67} \\
\midrule
\multicolumn{9}{l}{\textit{BinaSpace-trained models and controlled variants}} \\
BAT-Finetuned~\cite{zheng2024bat} & 58.20 & 38.97 & 37.71 & 33.06 & 28.37 & 40.44 & 51.17 & 39.90 \\
Global temporal tokens & 79.54 & 87.38 & 79.21 & 70.70 & 77.48 & 72.60 & 57.66 & 76.37 \\
SpaceSlot w/o competition & \underline{80.16} & \underline{92.43} & \underline{82.57} & \underline{72.63} & \underline{77.98} & \underline{72.80} & \underline{58.15} & \underline{78.88} \\
SpaceSlot & \textbf{80.50} & \textbf{94.10} & \textbf{85.33} & \textbf{75.78} & \textbf{83.59} & \textbf{78.00} & \textbf{64.11} & \textbf{82.25} \\
\bottomrule
\end{tabularx}
\caption{Multiple-choice accuracy (\%) on the held-out 40K BinaSpace-QA test set. Off-the-shelf models receive no BinaSpace training; BAT-Finetuned and SpaceSlot variants use the same QA split and evaluation protocol. Task-group scores are macro-averaged over sub-metrics, and Overall denotes micro accuracy across all questions. Bold = best, underlined = second-best.
}
\label{tab:binaspace_qa}
\end{table*}

\paragraph{Competitive source slots.}
Learnable source queries attend to the temporal memory to obtain one summary per slot, which conditions a competitive cross-attention module. Let $A_{s,q,k}$ denote the signed attention logit between query position $q$ of slot $s$ and memory position $k$. Memory-position ownership is normalized across slots:
\begin{equation}
o_{s,k}=\operatorname{softmax}_{slot}
\left(\sum_q A_{s,q,k}\right).
\end{equation}
The ownership scores modulate the logits before the standard softmax over temporal memory:
\begin{equation}
\widetilde A_{s,q,k}=S\,o_{s,k}A_{s,q,k},
\qquad
P_{s,q,k}=\operatorname{softmax}_{k}
\left(\widetilde A_{s,q,k}\right).
\end{equation}
Because the logits are signed, this operation acts as a slot-coupled specialization bias rather than a monotonic ownership mask. The resulting context is combined with a projected memory residual to produce $\mathbf H_s$, encouraging slot differentiation while preserving shared local information. When $S=1$, $o_{1,k}=1$ and the module reduces to standard cross-attention.

\begin{table}[t!]
\centering
\small
\renewcommand{\arraystretch}{1.08}
\begin{tabularx}{\columnwidth}{l *{5}{>{\centering\arraybackslash}X}}
\toprule
\textbf{Model} & \textbf{Sem.} & \textbf{Sta.} & \textbf{Dyn.} & \textbf{Rel.} & \textbf{Overall} \\
\midrule
Chance level & 29.23 & 25.49 & 36.50 & 50.40 & 31.44 \\
Question--only & 42.44 & 30.59 & 38.36 & 51.87 & 35.67 \\
Spatial shuffle & 79.44 & 31.67 & 40.49 & 53.57 & 38.49 \\
w/o pred. tokens & 76.20 & 81.26 & 73.22 & 59.58 & 76.33 \\
w/o late. tokens & 74.73 & 80.36 & 75.50 & 58.25 & 76.03 \\
Full interface & \textbf{80.50} & \textbf{87.41} & \textbf{79.66} & \textbf{64.11} & \textbf{82.25} \\
\bottomrule
\end{tabularx}
\caption{Language-interface and audio-grounding ablations on
BinaSpace-QA. Sta. = Static, Dyn. = Dynamic, Rel. = Relation.
Spatial shuffle denotes audio inputs with preserved semantic content but randomly re-rendered spatial configurations.
All variants retain the shared semantic tokens.}
\label{tab:interface_ablation}
\end{table}

\paragraph{Spatial and semantic prediction.}
Each slot predicts existence, sound class, motion type, and frame-wise azimuth, elevation, and distance. Angular targets use normalized sine--cosine representations, distance is regressed in log space using slot and loudness features, and motion prediction combines temporal summaries with first-order variation.

Because source order is arbitrary, predicted slots are aligned with reference sources by Hungarian matching~\cite{kuhn1955hungarian}:
\begin{equation}
\pi^{*}=\arg\min_{\pi\in\Pi}
\sum_{j=1}^{S_{\mathrm{gt}}}
\mathcal C(\hat{\mathcal Y}_{\pi(j)},\mathcal Y_j),
\end{equation}
where $\mathcal C$ combines trajectory-direction and distance discrepancies. After assignment, the encoder is trained with weighted geometry, motion, existence, class, and loudness losses:

\begin{equation}
\mathcal L_{\mathrm{enc}}=
\sum_{r\in\mathcal R}\lambda_r\mathcal L_r,
\quad
\mathcal R=\{\mathrm{geo},\mathrm{mot},\mathrm{exist},\mathrm{cls},\mathrm{loud}\}.
\end{equation}
The geometry term includes angular losses on normalized sine--cosine vectors and an $\ell_1$ loss on log distance; motion and class use cross entropy, existence uses binary cross entropy, and the loudness term supervises the auxiliary range branch.

\subsection{SpaceSlot Language Interface}

The language interface converts the shared semantic feature $\mathbf h^{\mathrm{sem}}$, source-specific temporal features $\{\mathbf H_s\}_{s=1}^{S}$, and structured predictions $\{\hat{\mathcal Y}_s\}_{s=1}^{S}$ into scene, latent-slot, and prediction tokens, respectively:
\begin{equation}
\mathbf Z^{\mathrm{in}}=
\left[
\mathbf Z^{\mathrm{sem}};
\mathbf Z_1^{\mathrm{slot}};
\mathbf Z_1^{\mathrm{pred}};
\ldots;
\mathbf Z_S^{\mathrm{slot}};
\mathbf Z_S^{\mathrm{pred}}
\right].
\end{equation}
A Q-Former fuses these tokens with learnable queries and projects its outputs into the LLM embedding space, where they are prepended to the textual question. This slot-wise organization combines continuous acoustic dynamics with explicit geometry, motion, existence, and class information while maintaining source-wise organization.

\subsection{Training Strategy}

SpaceSlot is trained in four stages, as shown in Figure~\ref{fig:spatial_method_overview}(c). E1 trains a single-slot encoder on single-source scenes, and E2 initializes from E1, expands the encoder to two slots, and trains on mixed single- and multi-source scenes using Hungarian matching and single-source replay. With the spatial encoder frozen, L1 trains only the Q-Former with caption supervision while keeping the LLM frozen, whereas L2 adapts the Q-Former and LLM LoRA parameters with QA supervision. Both language stages use the standard autoregressive objective. This curriculum first learns source-level perception and then aligns it with language generation.

\section{Experiments}

\subsection{Experimental Setup}

We train SpaceSlot on BinaSpace using the four-stage curriculum in Figure~\ref{fig:spatial_method_overview}(c). E1 uses 200K single-source clips, E2 uses 50K single-source and 100K multi-source clips, and L1/L2 use 500K captions and 570K QA examples while keeping the spatial encoder frozen. The full model combines the SpaceSlot encoder, a slot-wise Q-Former, and Qwen2.5-7B-Instruct~\cite{qwen2.5}. Primary architectural comparisons use controlled variants sharing the same backbone, BinaSpace splits, and training budget. Off-the-shelf models and BAT-Finetuned provide zero-shot and prior-interface adaptation references, respectively. All results are from single runs.

Source-level perception is evaluated on the BinaSpace test split using spherical DoA error, distance MAE, Dist@0.5, motion accuracy, and sound-class accuracy after slot matching. Language reasoning is evaluated by multiple-choice accuracy on BinaSpace-QA and the \textit{Foundational Perception} and \textit{Spatial Reasoning} subsets of STAR-Bench~\cite{liu2025star}. For BinaSpace-QA, all models use the same prompts and answer normalization; external STAR-Bench baseline scores are taken from the reported leaderboard. Further dataset, implementation and evaluation details are in the appendix.

\subsection{Spatial Encoder Evaluation}

Table~\ref{tab:encoder_ablation} evaluates the encoder design and training curriculum. Removing the loudness pathway increases the E1 distance error from 0.54 to 0.95~m and consistently degrades ranging after E2. Slot competition mainly benefits two-source perception, reducing DoA error from $33.10^\circ$ to $28.55^\circ$ and improving distance and class prediction. E1 initialization and single-source replay are also necessary to preserve single-source capability while learning two-source assignment. Together, the results support complementary energy cues, competitive slot differentiation, and staged mixed-source training.

\begin{figure}[t!]
\centering
\includegraphics[width=0.95\columnwidth]{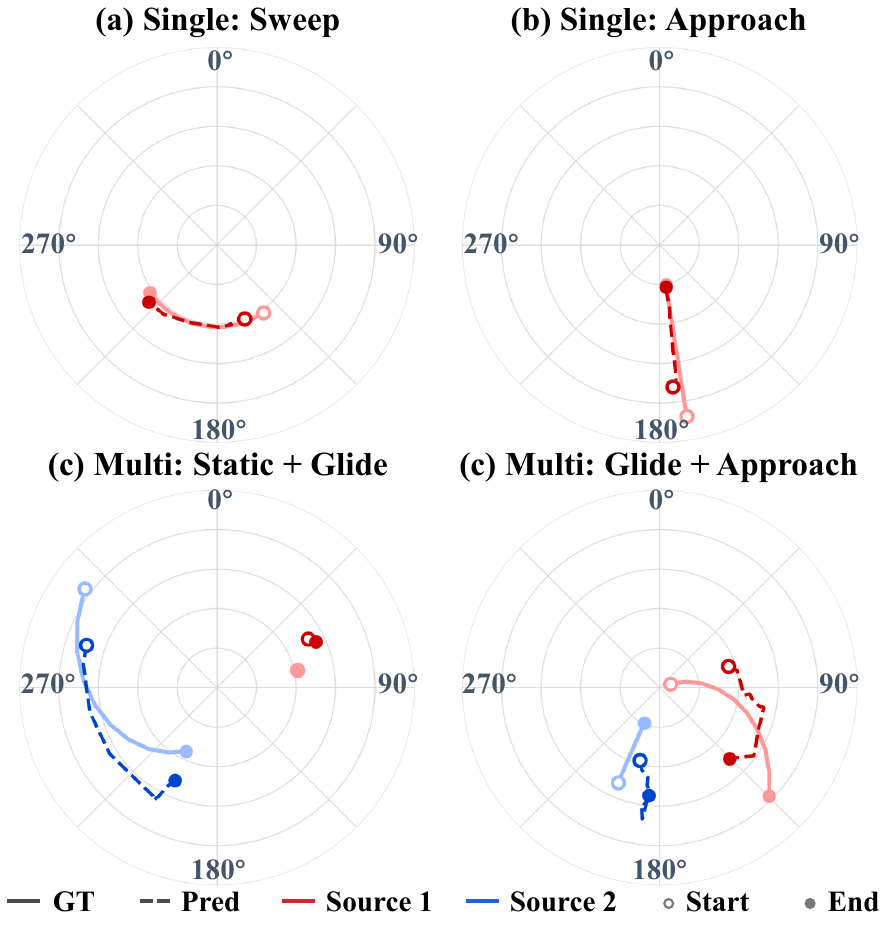}
\caption{
Representative source-wise trajectory predictions for
single- and multi-source scenes. Polar angle denotes azimuth and
radius denotes distance.
}
\label{fig:encoder_case_study}
\end{figure}

Figure~\ref{fig:encoder_case_study} illustrates the corresponding trajectory behavior. Single-source predictions recover the main angular and distance trends, whereas two-source cases exhibit larger frame-level deviations but retain the overall source-specific motion patterns. Additional diagnostics in the appendix show that competition improves temporal slot consistency from 83.39\% to 90.71\%, while loudness conditioning remains beneficial under RMS normalization and independent source-gain shifts, supporting stable slot organization and gain-robust ranging.

\subsection{BinaSpace-QA Evaluation}

Table~\ref{tab:binaspace_qa} reports results on BinaSpace-QA. Off-the-shelf models remain below 41\% overall, indicating limited zero-shot grounding in binaural geometry and motion. BAT-Finetuned reaches 39.90\%, suggesting limitations of its globally aggregated interface. With the same backbone, data, and training budget, global temporal tokens, non-competitive slots, and SpaceSlot achieve 76.37\%, 78.88\%, and 82.25\%, respectively, isolating the effects of source organization and slot competition. Gains concentrate on dynamic attributes and two-source relations, with little semantic change, indicating that source differentiation mainly benefits higher-level spatial reasoning.

Table~\ref{tab:interface_ablation} further verifies audio grounding. Question-only performance is modestly above chance, suggesting residual language priors, while spatially shuffled audio preserves semantic recognition but degrades spatial, dynamic, and relational accuracy. Latent tokens provide stronger overall performance, whereas prediction tokens are particularly useful for dynamic questions; combining both yields the best results across all task groups. As a controlled multiple-choice benchmark, BinaSpace-QA evaluates structured spatial and motion reasoning at the task-defined resolution rather than open-ended generation or continuous coordinate recovery.

\subsection{Out-of-Domain Evaluation}

We evaluate out-of-domain behavior through zero-shot reasoning on STAR-Bench and encoder adaptation to real recordings on LOCATA~\cite{evers2020locata} and MRSAudio~\cite{guo2026mrsaudio}. As shown in Table~\ref{tab:starbench}, SpaceSlot obtains the strongest Range, Localization, and Trajectory scores among the evaluated models, with clear gains on localization and motion reasoning. Table~\ref{tab:real_recording_probe} reveals a simulation-to-real gap under direct transfer, while lightweight calibration on disjoint real-recording splits improves azimuth and distance estimation on held-out test sets. Given their limited scale, these experiments diagnose domain shift and adaptation feasibility rather than establish real-recording state of the art. Together, the results indicate competitive cross-benchmark reasoning and improved real-recording performance after lightweight calibration.

\begin{table}[t]
\centering
\small
\setlength{\tabcolsep}{4pt}
\renewcommand{\arraystretch}{1.1}
\resizebox{\columnwidth}{!}{%
\begin{tabular}{lccccc}
\toprule
\multirow{2}{*}{\textbf{Model}}
  & \multicolumn{2}{c}{\textbf{Foundational}}
  & \multicolumn{3}{c}{\textbf{Spatial Reasoning}} \\
\cmidrule(lr){2-3}\cmidrule(lr){4-6}
  & \textbf{Range} & \textbf{Sens.}
  & \textbf{Local.} & \textbf{Relation} & \textbf{Traj.} \\
\midrule
BAT
  & 22.81 & 6.25
  & 0.00  & 0.00  & 0.00  \\
Kimi-Audio
  & 23.29 & 27.50
  & 27.56 & 38.94 & 44.03 \\
MiDashengLM
  & 36.94 & 30.78
  & \underline{43.11} & 45.43 & \underline{46.23} \\
Gemini 2.5 Pro
  & \underline{39.90} & \textbf{51.13}
  & 40.87 & \textbf{48.97} & 45.28 \\
SpaceSlot
  & \textbf{42.82} & \underline{46.01}
  & \textbf{58.30} & \underline{48.67} & \textbf{53.77} \\
\bottomrule
\end{tabular}%
}
\caption{Zero-shot evaluation on the STAR-Bench spatial subset~\cite{liu2025star}. SpaceSlot receives no STAR-Bench training or adaptation. Sens.: Sensitivity; Local.: Localization; Traj.: Trajectory. All values are average accuracy (\%). Baseline results are taken from the STAR-Bench leaderboard.}
\label{tab:starbench}
\end{table}

\begin{table}[t]
\centering
\small
\setlength{\tabcolsep}{2.5pt}
\renewcommand{\arraystretch}{1.08}
\begin{tabularx}{\columnwidth}{ll *{5}{>{\centering\arraybackslash}X}}
\toprule
\textbf{Dataset} & \textbf{Setting}
& \textbf{Calib. N} & \textbf{Test N}
& \textbf{Az$\downarrow$}
& \textbf{Dist$\downarrow$}
& \textbf{\begin{tabular}[c]{@{}c@{}}Dist$\uparrow$\\ @0.5\end{tabular}} \\
\midrule
LOCATA
& Zero-shot
& 0 & 10
& 35.41 & 0.67 & 37.50 \\
LOCATA
& Calibrated
& 38 & 10
& 12.65 & 0.45 & 65.36 \\
\midrule
MRSAudio
& Zero-shot
& 0 & 100
& 28.10 & 0.72 & 58.23 \\
MRSAudio
& Calibrated
& 500 & 100
& 14.22 & 0.29 & 83.99 \\
\bottomrule
\end{tabularx}
\caption{Encoder transfer to real recordings on disjoint LOCATA and MRSAudio splits. Zero-shot and calibrated models are evaluated on the same held-out test split for each dataset. N counts 10-s clips; Az and Dist are mean absolute errors in degrees and meters, respectively; Dist@0.5 is frame accuracy within 0.5\,m (\%).}
\label{tab:real_recording_probe}
\end{table}

\subsection{Discussion and Limitations}

Fine-grained perception and language reasoning are related but distinct: two-source coordinate estimation remains difficult, whereas QA often relies on coarser spatial and motion cues. BinaSpace deliberately prioritizes fully specified source-level trajectories and controlled variation in motion and scene composition, enabling diagnostic evaluation of source-aware audio-language models. This controlled setting does not replace naturally recorded scenes with individualized HRTFs, irregular motion, or denser source mixtures. Zero-shot STAR-Bench results support cross-benchmark transfer, while the real-recording experiments should be interpreted as limited-scale calibration probes.

\section{Conclusion}

We introduced BinaSpace and SpaceSlot for spatial perception and language reasoning in dynamic binaural scenes. BinaSpace contains 333K rendered clips and 610K QA pairs with source-level supervision across single- and two-source scenes. SpaceSlot establishes source correspondence through competitive temporal slots and preserves both latent acoustic evidence and aligned explicit predictions for spatial QA. Controlled comparisons show that source organization benefits dynamic and relational reasoning and that the two evidence types are complementary. More broadly, these findings suggest that source-wise organization provides a useful intermediate representation between fine-grained binaural perception and task-defined spatial reasoning under overlapping and dynamic conditions. SpaceSlot also shows competitive transfer on STAR-Bench and improved real-recording performance after lightweight calibration. These results provide a controlled benchmark and framework for connecting source-level spatial perception with language reasoning, while naturally recorded and denser multi-source scenes remain for future study.

\section*{Acknowledgments}
This work was supported by the New Generation Artificial Intelligence-National Science and Technology Major Project (Grant No. 2026ZD0125001).

\bibliography{aaai2027}

\end{document}